\documentclass[11pt]{article}
\usepackage{amsfonts}
\usepackage{mathrsfs}
\usepackage{amsthm}
\usepackage{amssymb}
\usepackage{amsmath}
\usepackage{enumerate}
\usepackage{colortbl}
\usepackage{subfigure}
\usepackage{graphicx}
\usepackage{geometry}
\usepackage{amscd}

\theoremstyle{plain}
\newtheorem{theorem}{Theorem}[section]
\newtheorem{proposition}[theorem]{Proposition}
\newtheorem{corollary}[theorem]{Corollary}
\newtheorem{lemma}[theorem]{Lemma}

\theoremstyle{definition}
\newtheorem{definition}{Definition}[section]

\theoremstyle{remark}
\newtheorem{remark}{\textbf{Remark}}[section]

\theoremstyle{example}
\newtheorem{example}{Example}[section]

\numberwithin{equation}{section}

\title{Producing Poisson Distribution with Quantum Walk on IDH}

\author{Ce Wang \footnote{Author to whom correspondence should be addressed: cewangwhu@163.com}\\
    Shanghai Institute for Mathematics and Interdisciplinary Sciences (SIMIS)\\
    Shanghai 200433, China}

\begin{document}
\maketitle

\noindent\textbf{Abstract.}\ \
In this paper, we introduce and investigate a model of discrete-time quantum walk (DTQW) on the infinite dimensional hypercube (IDH),
which is a novel example of locally infinite graphs. Our main finding is that a DTQW on the IDH can exhibit oscillatory localization,
and moreover it can produce any probability distribution on the nonnegative integer set, especially the Poisson distribution.
To support our main finding, we introduce a concept of infinite coin operator system (ICOS) on the coin space,
and establish a criterion for checking wether or not a sequence of operators is an ICOS;
We prove that an ICOS generates a unitary operator on the space of square summable functions
defined on the vertex set of the IDH and valued in the coin space, and with such a unitary operator as the evolution operator
we construct a model of DTQW on the IDH; We introduce a concept of Bernoulli transform based on coin space-valued Bernoulli noise functionals,
and with this transform as the key tool we build a formula for calculating probability distributions of the model;
Finally using this formula we verify our main finding. Some other related results are also proven.
\vskip 2mm

\noindent\textbf{Keywords.}\ \ Quantum Bernoulli noise; Quantum walk; Infinite dimensional hypercube; Probability distribution.
\vskip 2mm

\noindent\textbf{Mathematics Subject Classification.}\ \ 81S25.

\section{Introduction}\label{sec-1}

As quantum mechanical counterparts of classical random walks, quantum walks (also known as quantum random walks)
have found wide applications in many research fields such as quantum computation, quantum simulation and quantum probability.
Due to the quantum interference effects, quantum walks greatly outperform random walks at certain computational tasks,
and moreover it has turned out that quantum walks constitute universal models of quantum computation.
For reviews and books on the theory of quantum walks and its applications, we mention Kempe \cite{kempe}, Kendon \cite{kendon},
Konno \cite{konno-1}, Cantero et al. \cite{cantero}, Venegas-Andraca \cite{venegas},  Manouchehri and Wang \cite{manouchehri},
and the more recent monograph by Godsil and Zhan \cite{godsil}.

Mathematically, a quantum walk is an evolution model based on a graph, hence its dynamics depends
on the topology of the graph \cite{venegas}. Naturally, graphs are classified into two categories: locally finite ones
and locally infinite ones, although these two categories are not the complement of each other. Each vertex of a locally finite graph (LFG)
has only finitely many nearest neighbors, whereas each vertex of a locally infinite graph (LIG) has infinitely many nearest neighbors.
In the past three decades, considerable amount of researches have been done on quantum walks on LFGs
(see, e.g. \cite{cedzich, godsil, han, higuchi, komatsu, konno-2, machida, segawa, venegas, yang} and references therein).
To the best of our knowledge, however, little attention has been paid to quantum walks on LIGs.

Hypercubes play an important role in mathematically modeling problems in mathematical physics.
In statistical physics, hypercubes serve as the configuration spaces of various mean-field spin glass models \cite{tala}.
In mathematical biology, the REM House-of Cards model just takes a hypercube as its space of gene types \cite{baake}.
More notably, in quantum information theory, hypercubes are often used to model the testing grounds of quantum annealing algorithms
for searches in unstructured energy landscapes \cite{jorg}.

However, hypercubes are finite graphs. Recently, an infinite counterpart of hypercubes, called the infinite dimensional hypercube (IDH),
has been introduced by Zhang and Wang in order to build an alternative model of random Schr\"{o}dinger operator \cite{ZW2023}.
From a perspective of graph theory, the IDH belongs to the category of LIGs and can be viewed as the inductive limit of all hypercubes.
Additionally, its vertex set admits a group structure, which makes it possible to play a role in
understanding Anderson localization \cite{ZW2023}. Thus, as a novel example of LIGs, the IDH might deserve consideration
from a viewpoint of quantum walk.

In this paper, we would like to introduce and investigate a model of discrete-time quantum walk (DTQW) on the IDH.
Our main work is as follows.

\begin{itemize}
  \item We introduce a concept of an infinite coin operator system (ICOS) on the coin space and obtain a criterion for
        checking whether or not a sequence of operators is an ICOS (see Subsection~\ref{subsec-coin}).
  \item We prove that an ICOS generates a unitary operator on the space of square summable functions defined on the vertex set of the IDH
        and valued in the coin space. With such a unitary operator as the evolution operator, we then build a model of DTQW on the IDH
        (see Subsection~\ref{subsec-model}).
  \item We introduce a concept of Bernoulli transform based on coin space-valued Bernoulli noise functionals,
        and with this transform as the key tool we establish a formula for calculating probability distributions of the model
        (see Subsections~\ref{subsec-coin-space-valued-functional}, \ref{subsec-bernoulli-transform} and \ref{subsec-PD-formula-mainfinding}).
  \item We prove that the model can exhibit oscillatory localization, and moreover it can produce any probability distribution
        on the nonnegative integer set, especially the Poisson distribution (see Subsection~\ref{subsec-PD-formula-mainfinding}).
\end{itemize}

We mention that Konno \cite{konno-3} showed for the first time that a $2$-state DTQW on the integer lattice $\mathbb{Z}$ can produce the
uniform measure as its a stationary measure. In 2015, Machida \cite{machida} showed a similar result for a $3$-state DTQW on $\mathbb{Z}$.
In 2022, the author \cite{simis-wang-2022} proved that a DTQW on a hypercube can also produce the uniform measure on that hypercube.
Note that both $\mathbb{Z}$ and hypercubes are LFGs, whereas the IDH is a LIG.

\textbf{Notation and conventions.} Throughout this paper, $\mathbb{N}$ always denotes the nonnegative integer set, while letters like
$j$, $k$, $m$ and $n$ signify its elements, namely nonnegative integers. An inner product is conjugate linear in the first variable
and linear in the second variable. By a bounded operator we always mean a bounded linear operator. If $A$ is a bounded operator on
a Hilbert space, then $A^*$ stands for its adjoint.

\section{Model}\label{sec-2}

In the present section, we first introduce some concepts and prove some results, which we will use later.
And then we construct our model of DTQW on the IDH. Finally, we provide a physical interpretation for the model.

\subsection{Infinite dimensional hypercube}\label{subsec-IDH}

Recall that $\mathbb{N}$ denotes the nonnegative integer set. Let $\Gamma$ be its finite power set, namely
\begin{equation}\label{eq-finite-power-set}
  \Gamma = \big\{\sigma \mid \sigma\subset \mathbb{N},\, \#(\sigma)<\infty\big\},
\end{equation}
where $\#(\sigma)$ means the cardinality of a set $\sigma$. It can be shown that $\Gamma$ is countably infinite as a set.
For $\sigma$, $\tau\in \Gamma$, we write $\sigma\triangle \tau$ for their symmetric difference,
i.e. $\sigma\triangle \tau=(\sigma\setminus\tau)\cup (\tau\setminus\sigma)$.
We introduce an adjacency relation ``$\sim$'' in $\Gamma$ as follows: two elements $\sigma$, $\tau\in \Gamma$ are said to be adjacent, written $\sigma\sim \tau$, if $\#(\sigma\triangle \tau)=1$.
With this adjacency relation, $\Gamma$ forms an infinite graph, which we denote by $(\Gamma,\sim)$.

\begin{definition}\cite{ZW2023,ZWF-1}\label{def-IDH}
The graph $(\Gamma,\sim)$ is called the infinite dimensional hypercube, the IDH for short.
\end{definition}

By convention, $\Gamma$ is called the vertex set of $(\Gamma,\sim)$, and in particular its elements are called vertices of $(\Gamma,\sim)$.
The edge set of $(\Gamma,\sim)$ is $\big\{\{\sigma, \tau\} \mid \sigma,\, \tau\in \Gamma,\, \sigma\sim \tau\big\}$.
For a vertex $\sigma\in\Gamma$, we write $\mathcal{N}(\sigma):=\{\tau \in\Gamma\mid \tau\sim \sigma\}$,
namely the set consisting of all vertices that are adjacent to $\sigma$. Elements of $\mathcal{N}(\sigma)$ are usually known
as nearest neighbors of vertex $\sigma$. It can be shown that $\mathcal{N}(\sigma)$ has a representation of the form
\begin{equation}\label{eq-nearest-neighbor}
\mathcal{N}(\sigma)=\big\{\sigma \triangle k \mid k\geq 0 \big\},
 \end{equation}
where $\sigma\triangle k : = \sigma\triangle\{k\}$ and $k\geq 0$ means that $k$ runs over $\mathbb{N}$.
The above representation shows that every vertex of $(\Gamma,\sim)$ has infinitely many nearest neighbors.
Thus $(\Gamma,\sim)$ is a LIG (locally infinite graph). Note that, for each $k\geq 0$, the mapping $\sigma\mapsto \sigma\triangle k$ is a bijection from $\Gamma$ to itself.

We denote by $l^2(\Gamma)$ the usual space of square summable complex-valued functions defined on $\Gamma$
and by $\langle\cdot,\cdot\rangle_{l^2(\Gamma)}$ the inner product in it.
Then, as a complex Hilbert space, $l^2(\Gamma)$ has an orthonormal basis (ONB) of the form $\{\delta_{\tau}\mid \tau\in \Gamma\}$,
where $\delta_{\tau}$ is the function on $\Gamma$ defined by $\delta_{\tau}(\sigma)=1$ for $\sigma=\tau$ and
$\delta_{\tau}(\sigma)=0$ for $\sigma\in \Gamma$ with $\sigma\ne \tau$. In what follows, we call $\{\delta_{\tau}\mid \tau\in \Gamma\}$
the canonical ONB for $l^2(\Gamma)$.

\begin{lemma}\cite{ZWF-1}\label{lem-shift-operator}
For each $k\geq 0$, there exists a self-adjoint unitary operator $S_k$ on $l^2(\Gamma)$ such that
\begin{equation}\label{eq}
  S_k \delta_{\tau} = \delta_{\tau\triangle k},\quad \tau\in \Gamma.
\end{equation}
Moreover, the family $\{S_k\mid k\geq 0\}$ is commuting in the sense that
$S_jS_k = S_k S_j$ for all $j$, $k\geq 0$.
\end{lemma}

Due to their close connections to the topology of $(\Gamma,\sim)$, operators $S_k$, $k\geq 0$, are called shift operators on $(\Gamma,\sim)$.

\begin{lemma}\cite{ZWF-1}\label{lem-shift-operator-representation}
Given $k\geq 0$ and $f\in l^2(\Gamma)$, $S_kf$ has a representation of the form
\begin{equation}\label{eq}
  [S_kf](\sigma) = f(\sigma\triangle k),\quad \sigma\in \Gamma,
\end{equation}
where $[S_kf](\sigma)$ denotes the value taken by $S_kf$ at $\sigma$.
\end{lemma}

\subsection{Coin space and operators}\label{subsec-coin}

To construct a model of DTQW, one needs an auxiliary space (known as a coin space) to reflect the degrees of internal freedom.
Throughout this paper, we always assume that $\mathcal{K}$ is a complex Hilbert space of infinite dimension and
$\{e_k\mid k\geq 0\}$ is an ONB for $\mathcal{K}$. We take $\mathcal{K}$ as our coin space in the following discussions.

\begin{definition}
A sequence $\mathfrak{C}=\{C_k \mid k\geq 0\}$ of bounded operators on $\mathcal{K}$ is called an infinite coin operator system (ICOS)
if it satisfies the following two conditions:
\begin{enumerate}
  \item[(1)]\  $C_j^*C_k = C_j C_k^* =0$ for all $j$, $k\geq 0$ with $j\neq k$;
  \item[(2)]\  there exists a unitary operator $U$ on $\mathcal{K}$ such that in the sense of strong convergence
  one has
  \begin{equation}\label{eq}
    \sum_{k=0}^{\infty}C_k = U\qquad \mbox{and}\qquad \sum_{k=0}^{\infty}C_k^* = U^*,
  \end{equation}
\end{enumerate}
where $\sum_{k=0}^{\infty}$ means to sum over $\mathbb{N}$.
\end{definition}

We note that an operator series $\sum_{k=0}^{\infty}T_k$ on $\mathcal{K}$ is said to converge strongly if the vector series
$\sum_{k=0}^{\infty}T_ku$ converges in $\mathcal{K}$ for all $u\in \mathcal{K}$. The next two propositions reveal basic properties
of an ICOS.

\begin{proposition}\label{prop-2-3}
Let $\mathfrak{C}=\{C_k \mid k\geq 0\}$ be an ICOS on $\mathcal{K}$. Then, in the sense of strong convergence, it holds true that
\begin{equation*}
  \sum_{k=0}^{\infty}C_k^*C_k = \sum_{k=0}^{\infty}C_kC_k^* = I_{\mathcal{K}},
\end{equation*}
where $I_{\mathcal{K}}$ means the identity operator on $\mathcal{K}$.
\end{proposition}

\begin{proof}
Set $A_n = \sum_{k=0}^nC_k$ for $n\geq 0$. Then, we have $A_n^*=\sum_{k=0}^nC_k^*$ for $n\geq 0$. By the definition of an ICOS,
there exists a unitary operator $U$ on $\mathcal{K}$ such that $\lim_{n\to \infty}A_n = U$ and
$\lim_{n\to \infty}A_n^* = U^*$ in the sense of strong convergence. On the other hand, a straightforward calculation gives
\begin{equation*}
  A_n^*A_n = \sum_{k=0}^nC_k^*C_k,\quad n\geq 0.
\end{equation*}
Thus, in the sense of strong convergence, we have
\begin{equation*}
  \sum_{k=0}^{\infty}C_k^*C_k
  = \lim_{n\to \infty}\sum_{k=0}^nC_k^*C_k
  = \lim_{n\to \infty} A_n^*A_n
  = U^*U
  = I_{\mathcal{K}}.
\end{equation*}
Similarly, we can show that $\sum_{k=0}^{\infty}C_kC_k^* = I_{\mathcal{K}}$ in the sense of strong convergence.
\end{proof}

\begin{proposition}\label{prop-2-4}
Let $\mathfrak{C}=\{C_k \mid k\geq 0\}$ be an ICOS on $\mathcal{K}$. Then, for all $k\geq 0$, both $C_k^*C_k$ and $C_kC_k^*$
are projection operators on $\mathcal{K}$.
\end{proposition}

\begin{proof}
Let $k\geq 0$ be given. Clearly, $C_k^*C_k$ is self-adjoint. Next, let us show that it is also idempotent.
In fact, by Proposition~\ref{prop-2-3}, we have
\begin{equation*}
  (C_k^*C_k)^2
   = C_k^*C_kC_k^*C_k
   = C_k^*\Big(\sum_{j=0}^{\infty} C_jC_j^*\Big)C_k
   = C_k^*I_{\mathcal{K}}C_k
   = C_k^*C_k,
\end{equation*}
where the strong convergence of $\sum_{j=0}^{\infty} C_jC_j^*$ is used. Thus $C_k^*C_k$ is a projection operator.
Similarly, we can show that $C_kC_k^*$ is also a projection operator.
\end{proof}

A sequence $\{P_k \mid k\geq 0\}$ of projection operators on $\mathcal{K}$ is called a resolution of the identity if it satisfies that
$P_jP_k =0$ for all $j$, $k\geq 0$ with $j\ne k$ and $\sum_{k=0}^{\infty}P_k = I_{\mathcal{K}}$ strongly.
The next theorem gives a criterion for checking whether or not a sequence of operators is an ICOS.

\begin{theorem}\label{thr-ICOS-characterization}
A sequence $\mathfrak{C}=\{C_k \mid k\geq 0\}$ of bounded operators on $\mathcal{K}$ is an ICOS if and only if
there exist a unitary operator $U$ and a resolution of the identity $\{P_k\mid k\geq 0\}$ on $\mathcal{K}$
such that $C_k=P_kU$, $k\geq 0$.
\end{theorem}

\begin{proof}
The ``only if'' part. It follows from the definition of an ICOS that there exists a unitary operator $U$ on $\mathcal{K}$ such that
\begin{equation}\label{eq-3-2}
  \sum_{k=0}^{\infty} C_k = U\quad \mbox{and}\quad \sum_{k=0}^{\infty} C_k^* = U^*,
\end{equation}
where both operator series converge strongly. Define $P_k = C_kC_k^*$ for $k\geq 0$. Then, by Proposition~\ref{prop-2-4},
we get a sequence $\{P_k\mid k\geq 0\}$ of projection operators. It is easy to see that $P_jP_k = C_jC_j^*C_kC_k^*=0$
for $j$, $k\geq 0$ with $j\ne k$. Additionally, by the definition of an ICOS, we find
\begin{equation*}
  \Big(\sum_{k=0}^n C_k\Big)\Big(\sum_{k=0}^n C_k^*\Big)
  = \sum_{k=0}^n C_kC_k^*
  = \sum_{k=0}^n P_k,\quad n\geq 0,
\end{equation*}
which together with (\ref{eq-3-2}) implies that $\sum_{k=0}^{\infty} P_k = UU^* = I_{\mathcal{K}}$,
where the operator series converges strongly. Thus, $\{P_k \mid k\geq 0\}$ is a resolution of the identity and
for each $k\geq 0$, we have
\begin{equation*}
  P_kU=C_kC_k^*\sum_{j=0}^{\infty}C_j=C_kC_k^*C_k=C_k \sum_{j=0}^{\infty}C_j^*C_j=C_kI_{\mathcal{K}}=C_k,
\end{equation*}
where the strong convergence is used.

The ``if'' part. For all $j$, $k\geq 0$ with $j\ne k$, it follows from $P_jP_k=0$ that
\begin{equation*}
  C_j^*C_k = (P_jU)^*(P_kU) = U^*P_jP_k U = 0,\quad
  C_jC_k^* = (P_jU)(P_kU)^* = P_jUU^*P_k = 0.
\end{equation*}
On the other hand, for all $n\geq 0$ we have
\begin{equation*}
\sum_{k=0}^n C_k = \Big(\sum_{k=0}^n P_k \Big)U\quad \mbox{and} \quad\sum_{k=0}^n C_k^* = U^*\Big(\sum_{k=0}^n P_k \Big),
\end{equation*}
which, together with $\sum_{k=0}^{\infty}P_k = I_{\mathcal{K}}$ strongly, implies that
\begin{equation*}
\sum_{k=0}^{\infty} C_k = U\quad \mbox{and} \quad\sum_{k=0}^{\infty} C_k^* = U^*,
\end{equation*}
where both operator series converge strongly.
\end{proof}

\begin{proposition}\label{prop-2-5}
Let $\mathfrak{C}=\{C_k \mid k\geq 0\}$ be  an ICOS on $\mathcal{K}$. Then, for all $ u\in \mathcal{K}$, it holds true that
\begin{equation}\label{eq}
  \|u\|_{\mathcal{K}}^2
  = \sum_{k=0}^{\infty}\|C_ku\|_{\mathcal{K}}^2.
\end{equation}
\end{proposition}

\begin{proof}
This is an immediate consequence of Theorem~\ref{thr-ICOS-characterization}.
\end{proof}

Recall that $\{e_k\mid k\geq 0\}$ is the ONB for $\mathcal{K}$. By convention, we use
$|e_k\rangle\!\langle e_k|$ to signify the $1$-dimensional projection operator associated with $e_k$, where $k\geq 0$.

\begin{example}\label{exam-2-1}
Let $U$ be a unitary operator on $\mathcal{K}$ and $C_k = |e_k\rangle\!\langle e_k|U$ for $k\geq 0$.
Then, by Theorem~\ref{thr-ICOS-characterization}, $\mathfrak{C}=\{C_k\mid k\geq 0\}$ forms an ICOS on $\mathcal{K}$.
We call it the standard ICOS generated by unitary operator $U$ on $\mathcal{K}$.

\end{example}

\subsection{Definition of model}\label{subsec-model}

By $l^2(\Gamma,\mathcal{K})$ we denote the space of square summable $\mathcal{K}$-valued functions defined on $\Gamma$, namely
\begin{equation}\label{eq-}
  l^2(\Gamma,\mathcal{K}):=\Big\{F\colon \Gamma\rightarrow \mathcal{K} \Bigm| \sum_{\sigma\in \Gamma}\|F(\sigma)\|_{\mathcal{K}}^2<\infty \Big\}
\end{equation}
with inner product $\langle \cdot,\cdot\rangle_{l^2(\Gamma;\mathcal{K})}$ given by
\begin{equation*}
  \langle F,G\rangle_{l^2(\Gamma;\mathcal{K})}
   = \sum_{\sigma\in \Gamma}\langle F(\sigma), G(\sigma)\rangle_{\mathcal{K}},\quad F,\, G\in l^2(\Gamma,\mathcal{K}),
\end{equation*}
where $\langle\cdot,\cdot\rangle_{\mathcal{K}}$ and $\|\cdot\|_{\mathcal{K}}$ stand for the inner product and norm in $\mathcal{K}$, respectively.
Given $f\in l^2(\Gamma)$ and $u\in \mathcal{K}$, we denote by $fu$ the function
$\sigma\mapsto f(\sigma)u$ on $\Gamma$, which clearly belongs to $l^2(\Gamma;\mathcal{K})$.
It can be shown that set $\{fu \mid f\in l^2(\Gamma), u\in \mathcal{K}\}$ is total in $l^2(\Gamma;\mathcal{K})$.
In particular, $l^2(\Gamma,\mathcal{K})$ has an ONB of the form $\{\delta_{\tau}e_k \mid \tau\in \Gamma,\, k\geq 0\}$,
where, as mentioned above, $\{\delta_{\tau} \mid \tau\in \Gamma\}$ is the canonical ONB for $l^2(\Gamma)$
and $\{e_k \mid k\geq 0\}$ is the ONB for $\mathcal{K}$.

\begin{theorem}\label{thr-evolution-operator}
Let $\mathfrak{C}=\{C_k \mid k\geq 0\}$ be an ICOS on $\mathcal{K}$. Then there exists a unitary operator $\mathsf{W}_{\mathfrak{C}}$
on $l^2(\Gamma,\mathcal{K})$ such that, for each $F\in l^2(\Gamma,\mathcal{K})$, $\mathsf{W}_{\mathfrak{C}}F$ has a representation of the form
\begin{equation}\label{eq-evolution-operator}
  [\mathsf{W}_{\mathfrak{C}}F](\sigma) = \sum_{k=0}^{\infty}C_kF(\sigma\triangle k),\quad \sigma\in \Gamma,
\end{equation}
where $[{\mathsf{W}_{\mathfrak{C}}F}](\sigma)$ means the value assumed by the function $\mathsf{W}_{\mathfrak{C}}F$ at vertex $\sigma$.
\end{theorem}

\begin{proof}
Let $F\in l^2(\Gamma,\mathcal{K})$. It follows from the bijectiveness of mapping $\sigma\mapsto \sigma\triangle k$ and Proposition~\ref{prop-2-5} that
\begin{equation*}
  \sum_{\sigma\in \Gamma}\sum_{k=0}^{\infty}\|C_kF(\sigma\triangle k)\|_{\mathcal{K}}^2
  = \sum_{\tau\in \Gamma}\sum_{k=0}^{\infty}\|C_kF(\tau)\|_{\mathcal{K}}^2
  = \sum_{\tau\in \Gamma}\|F(\tau)\|_{\mathcal{K}}^2
  < \infty,
\end{equation*}
which implies that $\sum_{k=0}^{\infty}C_kF(\sigma\triangle k)$ converges in $\mathcal{K}$ for all $\sigma\in \Gamma$
since it is an orthogonal series for each $\sigma\in \Gamma$.
By defining
\begin{equation*}
  G_F(\sigma) = \sum_{k=0}^{\infty}C_kF(\sigma\triangle k),\quad \sigma\in \Gamma,
\end{equation*}
we get a function $G_F\colon \Gamma\rightarrow \mathcal{K}$. Straightforward calculations yield
\begin{equation*}
  \sum_{\sigma\in \Gamma}\|G_F(\sigma)\|_{\mathcal{K}}^2
  = \sum_{\sigma\in \Gamma}\Big\|\sum_{k=0}^{\infty}C_kF(\sigma\triangle k)\Big\|_{\mathcal{K}}^2
  = \sum_{\tau\in \Gamma}\Big\|\sum_{k=0}^{\infty}C_kF(\tau)\Big\|_{\mathcal{K}}^2
  = \sum_{\tau\in \Gamma}\|F(\tau)\|_{\mathcal{K}}^2,
\end{equation*}
which implies that $G_F\in l^2(\Gamma;\mathcal{K})$ and $\|G_F\|_{l^2(\Gamma;\mathcal{K})}= \|F\|_{l^2(\Gamma;\mathcal{K})}$.
Now by defining
\begin{equation}\label{eq}
  \mathsf{W}_{\mathfrak{C}}F = G_F,\quad F\in l^2(\Gamma;\mathcal{K}),
\end{equation}
we get an operator $\mathsf{W}_{\mathfrak{C}}$ on $l^2(\Gamma;\mathcal{K})$. It is easy to verify that
$\mathsf{W}_{\mathfrak{C}}$ is linear, isometric and satisfies (\ref{eq-evolution-operator}).
To complete the proof, we still need to show that $\mathsf{W}_{\mathfrak{C}}$ is surjective.

Let $G\in l^2(\Gamma;\mathcal{K})$. In a similar way, we can show that there exists $F\in l^2(\Gamma;\mathcal{K})$ such that
\begin{equation*}
  F(\tau) = \sum_{j=0}^{\infty}C_j^*G(\tau\triangle j),\quad \tau\in \Gamma.
\end{equation*}
Using properties of an ICOS and the above euqality, we can obtain that
\begin{equation*}
  [\mathsf{W}_{\mathfrak{C}}F](\sigma)
     = \sum_{k=0}^{\infty}C_kF(\sigma\triangle k)
     = \sum_{k=0}^{\infty}C_k\sum_{j=0}^{\infty}C_j^*G(\sigma\triangle k\triangle j)
     = \sum_{k=0}^{\infty}C_kC_k^*G(\sigma)
     = G(\sigma),
\end{equation*}
where $\sigma\in \Gamma$. This just shows that $\mathsf{W}_{\mathfrak{C}}F=G$. Thus $\mathsf{W}_{\mathfrak{C}}$ is surjective.
In summary, $\mathsf{W}_{\mathfrak{C}}$ is a unitary operator on $l^2(\Gamma;\mathcal{K})$ and satisfies (\ref{eq-evolution-operator}).
\end{proof}

As is seen in Theorem~\ref{thr-evolution-operator}, unitary operator $\mathsf{W}_{\mathfrak{C}}$ is completely determined
by the ICOS $\mathfrak{C}=\{C_k \mid k\geq 0\}$. Hence we call it the unitary operator generated by $\mathfrak{C}$.

\begin{definition}\label{def-model}
Let $\mathfrak{C}=\{C_k \mid k\geq 0\}$ be an ICOS on $\mathcal{K}$. Consider an evolution model of the form
\begin{equation}\label{eq-model}
  F_n = \mathsf{W}_{\mathfrak{C}}^nF_0,\quad n\geq 0,
\end{equation}
where $\mathsf{W}_{\mathfrak{C}}^n:= [\mathsf{W}_{\mathfrak{C}}]^n$ with $\mathsf{W}_{\mathfrak{C}}$ being the unitary operator generated
by $\mathfrak{C}$ and $F_0\in l^2(\Gamma;\mathcal{K})$ with $\|F_0\|_{l^2(\Gamma;\mathcal{K})}=1$.
We call this model the DTQW on IDH with $\mathsf{W}_{\mathfrak{C}}$ as the evolution operator,
or the walk $\mathsf{W}_{\mathfrak{C}}$ for short.
\end{definition}

Note that, in this definition, one has $\|F_n\|_{l^2(\Gamma;\mathcal{K})}=1$ for all $n\geq0$ since $\mathsf{W}_{\mathfrak{C}}$
is a unitary operator and $\|F_0\|_{l^2(\Gamma;\mathcal{K})}=1$.

\subsection{Physical interpretation}

We denote by $l^2(\Gamma)\otimes \mathcal{K}$ the usual tensor space of $l^2(\Gamma)$ and $\mathcal{K}$.
Note that there exists a unitary isomorphism $\mathbb{J}\colon l^2(\Gamma;\mathcal{K})\rightarrow l^2(\Gamma)\otimes \mathcal{K}$ such that
\begin{equation}\label{eq-functionspace-tensorspace-isomorphism}
  \mathbb{J}(fu) = f\otimes u,\quad f\in l^2(\Gamma),\, u\in \mathcal{K}.
\end{equation}
$\mathbb{J}$ is usually referred to as the canonical isomorphism from $l^2(\Gamma;\mathcal{K})$ to $l^2(\Gamma)\otimes \mathcal{K}$.

\begin{proposition}\label{prop-lift-shift-operator}
For each $k\geq 0$, there exists a self-adjoint unitary operator $\mathsf{S}_k$ on $l^2(\Gamma;\mathcal{K})$ such that
\begin{equation}\label{eq-lift-shift-operator}
 \mathsf{S}_k(fu) = (S_kf)u,\quad f\in l^2(\Gamma),\, u\in \mathcal{K},
\end{equation}
where $S_k$ is the shift operator indicated in Lemma~\ref{lem-shift-operator}.
\end{proposition}

\begin{proof}
Set $\mathsf{S}_k = \mathbb{J}^{-1}(S_k\otimes I_{\mathcal{K}})\mathbb{J}$ for $k\geq 0$. Then, by Lemma~\ref{lem-shift-operator},
and properties of a unitary isomorphism, we know that each $\mathsf{S}_k$ is a self-adjoint unitary operator on $l^2(\Gamma;\mathcal{K})$
and satisfies (\ref{eq-lift-shift-operator}).
\end{proof}

For $k\geq 0$, as a self-adjoint unitary operator, $\mathsf{S}_k$ can be viewed as a lift of $S_k$ to $l^2(\Gamma; \mathcal{K})$.
The next proposition offers a representation of $\mathsf{S}_k$.

\begin{proposition}\label{prop-lift-shift-operator-represent}
Let $F\in l^2(\Gamma;\mathcal{K})$. Then, for each $k\geq 0$, $\mathsf{S}_kF$ has a representation of the form
\begin{equation}\label{eq-lift-shift-operator-represent}
  [\mathsf{S}_kF](\sigma) = F(\sigma\triangle k),\quad \sigma\in \Gamma,
\end{equation}
where $[\mathsf{S}_kF](\sigma)$ means the value taken by $\mathsf{S}_kF$ at $\sigma$.
\end{proposition}

\begin{proof}
Recall that $l^2(\Gamma,\mathcal{K})$ has an ONB of the form $\{\delta_{\tau}e_j \mid \tau\in \Gamma,\, j\geq 0\}$.
Let $k\geq 0$ be given. Then, by Proposition~\ref{prop-lift-shift-operator}
and Lemma~\ref{lem-shift-operator}, we have
\begin{equation*}
  \mathsf{S}_k(\delta_{\tau}e_j)
  = (S_k\delta_{\tau})e_j
  = \delta_{\tau \triangle k}e_j, \quad \tau\in \Gamma,\, j\geq 0.
\end{equation*}
Now let $\sigma\in \Gamma$. Then, straightforward calculations give
\begin{equation*}
\begin{split}
  [\mathsf{S}_kF](\sigma)
   & = \sum_{j=0}^{\infty}\langle \delta_{\sigma}e_j, \mathsf{S}_kF\rangle_{l^2(\Gamma;\mathcal{K})}e_j\\
   & = \sum_{j=0}^{\infty}\langle \mathsf{S}_k(\delta_{\sigma}e_j), F\rangle_{l^2(\Gamma;\mathcal{K})}e_j
     = \sum_{j=0}^{\infty}\langle \delta_{\sigma \triangle k}e_j, F\rangle_{l^2(\Gamma;\mathcal{K})}e_j
     = F(\sigma \triangle k).
\end{split}
\end{equation*}
Therefore (\ref{eq-lift-shift-operator-represent}) holds.
\end{proof}

Given a bounded operator $T$ on $\mathcal{K}$, there exists a bounded operator $\tilde{T}$ on $l^2(\Gamma;\mathcal{K})$ such that
$\|\tilde{T}\|=\|T\|$ and
\begin{equation}\label{eq}
  \tilde{T}F = T\circ F,\quad F\in l^2(\Gamma;\mathcal{K}),
\end{equation}
where $T\circ F$ stands for the composition of $T$ and $F$.
We call $\tilde{T}$ the lift of $T$ to $l^2(\Gamma;\mathcal{K})$.

\begin{theorem}\label{thr-evolution-operator-decomposition}
Let $\mathfrak{C}=\{C_k \mid k\geq 0\}$ be an ICOS on $\mathcal{K}$. Then, it holds in the sense of strong convergence that
\begin{equation}\label{eq-evolution-operator-decomposition}
  \mathsf{W}_{\mathfrak{C}} = \sum_{k=0}^{\infty}\mathsf{S}_k\tilde{C}_k,\quad
  \mathsf{W}_{\mathfrak{C}}^* = \sum_{k=0}^{\infty}\mathsf{S}_k \tilde{C}_k^*,
\end{equation}
where $\tilde{C}_k$ is the lift of $C_k$ to $l^2(\Gamma;\mathcal{K})$ and $\tilde{C}_k^*$ is its adjoint.
\end{theorem}

\begin{proof}
It can be shown that the sequence $\{\tilde{C}_k\mid k\geq 0\}$ makes an ICOS on $l^2(\Gamma;\mathcal{K})$ and satisfies a commutation
relation of the form $\mathsf{S}_k\tilde{C}_j= \tilde{C}_j\mathsf{S}_k$, $j$, $k\geq 0$.
Let us first show that the two operator series in (\ref{eq-evolution-operator-decomposition}) converge strongly.
It follows from the strong convergence of the operator series $\sum_{k=0}^{\infty} \tilde{C}_k^* \tilde{C}_k$ that
\begin{equation*}
a:= \sup_{n\geq 0}\Big\|\sum_{k=0}^{n} \tilde{C}_k^* \tilde{C}_k\Big\| <\infty.
\end{equation*}
For $n\geq 0$, write $\mathsf{W}_{\mathfrak{C},n} = \sum_{k=0}^{n} \mathsf{S}_k\tilde{C}_k$.
Then, by the definition of an ICOS as well as the self-adjointness and unitariness of $\mathsf{S}_k$, we find
\begin{equation*}
  \mathsf{W}_{\mathfrak{C},n}^*\mathsf{W}_{\mathfrak{C},n}
     = \Big(\sum_{k=0}^{n} \mathsf{S}_k \tilde{C}_k^*\Big)\Big(\sum_{k=0}^{n} \mathsf{S}_k\tilde{C}_k\Big)
     = \sum_{k=0}^{n} \tilde{C}_k^* \tilde{C}_k,\quad n\geq 0.
\end{equation*}
Thus, by a direct calculation we have
\begin{equation*}
  \|\mathsf{W}_{\mathfrak{C},n}\|^2 = \|\mathsf{W}_{\mathfrak{C},n}^*\mathsf{W}_{\mathfrak{C},n}\|
  = \Big\|\sum_{k=0}^{n} \tilde{C}_k^* \tilde{C}_k\Big\|
  \leq a,\quad n\geq 0,
\end{equation*}
which means that the operator sequence $(\mathsf{W}_{\mathfrak{C},n})_{n\geq 0}$ is uniformly bounded. Now, let $f\in l^2(\Gamma)$
and $u\in \mathcal{K}$ be given.
Then, for any $n$, $m\geq 0$ with $n>m$, we
\begin{equation*}
\begin{split}
  \|\mathsf{W}_{\mathfrak{C},n}(f u) - \mathsf{W}_{\mathfrak{C},m}(f u)\|^2_{l^2(\Gamma;\mathcal{K})}
  & = \Big\|\sum_{k=m+1}^{n}(S_kf)(C_ku)\Big\|^2_{l^2(\Gamma; \mathcal{K})}\\
  & = \sum_{k=m+1}^{n}\|(S_kf)(C_ku)\|^2_{l^2(\Gamma; \mathcal{K})}\\
  & = \|f\|_{l^2(\Gamma)}^2\sum_{k=m+1}^{n}\|C_ku\|_{\mathcal{K}}^2\\
  & = \|f\|_{l^2(\Gamma)}^2\Big\|\sum_{k=m+1}^{n}C_ku\Big\|_{\mathcal{K}}^2,
\end{split}
\end{equation*}
which, together with the strong convergence of the operator series $\sum_{k=0}^{\infty}C_k$,
implies that $\big(\mathsf{W}_{\mathfrak{C},n}(fu)\big)_{n\geq 0}$ converges in $l^2(\Gamma;\mathcal{K})$.
Note that the set $\{fu \mid f\in l^2(\Gamma),\, u\in \mathcal{K}\}$ is total in $l^2(\Gamma; \mathcal{K})$.
Thus, with the uniform boundedness of $(\mathsf{W}_{\mathfrak{C},n})_{n\geq 0}$, we know that
the sequence $(\mathsf{W}_{\mathfrak{C},n})_{n\geq 0}$ converges strongly on $l^2(\Gamma;\mathcal{K})$,
namely the operator series $\sum_{k=0}^{\infty} \mathsf{S}_k\tilde{C}_k$ converges strongly.
Similarly, we can show that the operator series $\sum_{k=0}^{\infty} \mathsf{S}_k\tilde{C}_k^*$
also converges strongly on $l^2(\Gamma; \mathcal{K})$.

To complete the proof, we still need to verify (\ref{eq-evolution-operator-decomposition}).
Let $\Phi\in l^2(\Gamma; \mathcal{K})$ be given. Then, for all $\sigma\in \Gamma$, we have
\begin{equation*}
 \Big[\sum_{k=0}^{\infty}\mathsf{S}_k\tilde{C}_k\Phi\Big](\sigma)
 = \sum_{k=0}^{\infty}(\tilde{C}_k\Phi)(\sigma\triangle k)
 = \sum_{k=0}^{\infty}C_k\Phi(\sigma\triangle k)
 = [\mathsf{W}_{\mathfrak{C}}\Phi](\sigma).
\end{equation*}
Thus $\sum_{k=0}^{\infty}\mathsf{S}_k\tilde{C}_k\Phi=\mathsf{W}_{\mathfrak{C}}\Phi$. This, together with the arbitrariness
of $\Phi\in l^2(\Gamma; \mathcal{K})$, implies that $\mathsf{W}_{\mathfrak{C}}=\sum_{k=0}^{\infty}\mathsf{S}_k\tilde{C}_k$ strongly.
Note that the operator series $\sum_{k=0}^{\infty}\mathsf{S}_k\tilde{C}_k^*$ converges strongly and
$\mathsf{S}_k\tilde{C}_k= \tilde{C}_k\mathsf{S}_k$ for all $k\geq 0$, hence we further have $\mathsf{W}_{\mathfrak{C}}^*=\sum_{k=0}^{\infty}\mathsf{S}_k\tilde{C}_k^*$ strongly.
This completes the proof.
\end{proof}

\begin{corollary}\label{coro-model-tensor-represent}
Let $\mathfrak{C}=\{C_k \mid k\geq 0\}$ be an ICOS on $\mathcal{K}$.  Then in the sense of strong convergence it holds that
\begin{equation*}
  \mathbb{J}\mathsf{W}_{\mathfrak{C}}\mathbb{J}^{-1}
   = \sum_{k=0}^{\infty}S_k\otimes C_k,
\end{equation*}
where $\mathbb{J}\colon l^2(\Gamma;\mathcal{K})\rightarrow l^2(\Gamma)\otimes \mathcal{K}$ is the unitary isomorphism
satisfying (\ref{eq-functionspace-tensorspace-isomorphism}) and $S_k$ is the shift operator indicated in Lemma~\ref{lem-shift-operator}.
\end{corollary}

\begin{equation*}
\begin{CD}
l^2(\Gamma,\mathcal{K})                             @< \mathbb{J}^{-1} <<        l^2(\Gamma)\otimes \mathcal{K}\\
@V \mathsf{W}_{\mathfrak{C}} VV                                   @VV \mathbb{J}\mathsf{W}_{\mathfrak{C}}\mathbb{J}^{-1} V \\
l^2(\Gamma,\mathcal{K})                             @>> \mathbb{J} >  l^2(\Gamma)\otimes \mathcal{K}
\end{CD}
\end{equation*}

According to Theorem~\ref{thr-evolution-operator-decomposition} and Corollary~\ref{coro-model-tensor-represent},
we come to a physical interpretation of model (\ref{eq-model}) as follows.
It might describe the evolution of a quantum system consisting of a quantum walker hopping on vertices of $(\Gamma,\sim)$.
The states of the system are represented by unit vectors in $l^2(\Gamma;\mathcal{K})\cong l^2(\Gamma)\otimes \mathcal{K}$,
where $l^2(\Gamma)$ provides the position information of the walker, while $\mathcal{K}$ together with $\mathfrak{C}=\{C_k\mid k\geq 0\}$
provides the information about its degrees of internal freedom. The probability of finding the walker at time $n\geq 0$
and vertex $\sigma$ is then defined by
\begin{equation}\label{eq-walk-probability}
  P_n(\sigma \!\mid\! F_0) : = \|[\mathsf{W}_{\mathfrak{C}}^nF_0](\sigma)\|_{\mathcal{K}}^2,
\end{equation}
where $F_0\in l^2(\Gamma;\mathcal{K})$ with $\|F_0\|_{l^2(\Gamma;\mathcal{K})}=1$ is the initial state,
while $F_n:= \mathsf{W}_{\mathfrak{C}}^nF_0$ is the state at time $n\geq 0$.

\begin{remark}\label{rem-2-1}
Fixing initial state $F_0\in l^2(\Gamma;\mathcal{K})$ and time $n\geq 0$, the function $\sigma\mapsto P_n(\sigma \!\mid\! F_0)$
just defines a probability distribution on $\Gamma$, which is called the probability distribution of the walk $\mathsf{W}_{\mathfrak{C}}$
at time $n$.
\end{remark}

\section{Bernoulli noise approach}

In this section, we present a Bernoulli noise approach to model (\ref{eq-model}). We first introduce a transform,
called Bernoulli transform, based on $\mathcal{K}$-valued Bernoulli noise functionals. And then we use this transform
to establish a formula for calculating probability distributions of the model. Finally we state and verify our main finding.
In the sequel, we keep calling model (\ref{eq-model}) the walk $\mathsf{W}_{\mathfrak{C}}$ for short.

Let $(\Omega,\mathscr{F},\mathbb{P})$ be a probability measure space and $\{Z_k \mid k\geq 0\}$ an independent sequence of standard Bernoulli random variables on $(\Omega,\mathscr{F},\mathbb{P})$. We assume that $\{Z_k\mid k\geq 0\}$ generates the $\sigma$-algebra $\mathscr{F}$
and moreover it has the chaotic representation property (see \cite{privault,WCL-2010} for details about this property).
Thus, from a viewpoint of functional analysis, complex-valued random variables on $(\Omega,\mathscr{F},\mathbb{P})$
can be viewed as functionals of $\{Z_k \mid k\geq 0\}$. In the literature, such functionals are usually known as Bernoulli noise functionals.

Let $\mathfrak{h}:= L^2(\Omega, \mathscr{F}, \mathbb{P})$ be the space of square integrable complex-valued random variables
on $(\Omega, \mathscr{F}, \mathbb{P})$. We denote by $\langle\cdot,\cdot\rangle_{\mathfrak{h}}$ the usual inner product
and by $\|\cdot\|_{\mathfrak{h}}$ the corresponding norm. Due to the chaotic representation property, $\mathfrak{h}$ has an ONB
of the form $\mathfrak{Z}: = \{Z_{\sigma}\mid \sigma\in \Gamma\}$, where $Z_{\emptyset}=1$ and
\begin{equation}\label{eq-2-5}
    Z_{\sigma} = \prod_{j\in \sigma}Z_j,\quad \text{$\sigma \in \Gamma$, $\sigma \neq \emptyset$},
\end{equation}
where $\Gamma$ is the vertex set of $(\Gamma,\sim)$ (see (\ref{eq-finite-power-set}) and discussions in Subsection~\ref{subsec-IDH}).

We call $\mathfrak{Z}$ the canonical ONB for $\mathfrak{h}$.
According to Reference~\cite{WCL-2010}, for each nonnegative integer $k\geq 0$, there exists a bounded operator $\partial_k$ on
$\mathfrak{h}$ such that
\begin{equation}\label{eq-2-8}
    \partial_k Z_{\sigma} = \mathbf{1}_{\sigma}(k)Z_{\sigma\setminus k},\quad \partial_k^{\ast} Z_{\sigma}
    = [1-\mathbf{1}_{\sigma}(k)]Z_{\sigma\cup k}\quad
    \sigma \in \Gamma,
\end{equation}
where $\sigma\setminus k=\sigma\setminus \{k\}$, $\sigma\cup k=\sigma\cup \{k\}$
and $\mathbf{1}_{\sigma}(k)$ the indicator of $\sigma$ as a subset of $\mathbb{N}$.

Operators $\partial_k$ and $\partial_k^{\ast}$ are known as the annihilation and
creation operators acting on Bernoulli functionals, respectively,
while the family $\{\partial_k, \partial_k^{\ast}\}_{k \geq 0}$ is referred to as quantum Bernoulli noises (QBN).

A typical property of QBN is that they satisfy
the canonical anti-commutation relations (CAR) in equal-time \cite{WCL-2010}.
More specifically, for $k$, $l\geq 0$, it holds true that
\begin{equation}\label{eq-2-9}
    \partial_k \partial_l = \partial_l\partial_k,\quad
    \partial_k^{\ast} \partial_l^{\ast} = \partial_l^{\ast}\partial_k^{\ast},\quad
    \partial_k^{\ast} \partial_l = \partial_l\partial_k^{\ast}\quad (k\neq l)
\end{equation}
and
\begin{equation}\label{eq-2-10}
   \partial_k\partial_k= \partial_k^{\ast}\partial_k^{\ast}=0,\quad
   \partial_k\partial_k^{\ast} + \partial_k^{\ast}\partial_k=I_{\mathfrak{h}},
\end{equation}
where $I_{\mathfrak{h}}$ is the identity operator on $\mathfrak{h}$.

\begin{lemma}\cite{WCL-2010}\label{lem-annihilation-creation-sum}
For $k\geq 0$, $\Xi_k:=\partial_k+\partial_k^*$ is a self-adjoint unitary operator on $\mathfrak{h}$
satisfying that
\begin{equation}\label{eq-annihilation-creation-sum}
  \Xi_k\xi = Z_k\xi, \quad \forall\,\xi\in \mathfrak{h},
\end{equation}
where $Z_k\xi$ means the usual pointwise product of $Z_k$ and $\xi$.
\end{lemma}

\subsection{$\mathcal{K}$-valued Bernoulli noise functionals}\label{subsec-coin-space-valued-functional}

Recall that $\mathcal{K}$ is our coin space and $\{e_k \mid k\geq 0\}$ the ONB for $\mathcal{K}$.
We write $L^2(\Omega;\mathcal{K})$ for the space of square integrable $\mathcal{K}$-valued Bernoulli noise functionals, namely
\begin{equation}\label{eq}
  L^2(\Omega;\mathcal{K})
  := \Big\{\Phi\colon \Omega \rightarrow\mathcal{K} \Bigm| \mbox{$\Phi$ is measurable and}\;
           \int_{\Omega}\|\Phi(\omega)\|_{\mathcal{K}}^2d\mathbb{P}(\omega) <\infty\Big\}
\end{equation}
with the inner product $\langle\cdot,\cdot\rangle_{L^2(\Omega;\mathcal{K})}$ given by
\begin{equation}\label{eq}
  \langle\Phi,\Psi\rangle_{L^2(\Omega;\mathcal{K})}
  = \int_{\Omega}\langle\Phi(\omega),\Psi(\omega)\rangle_{\mathcal{K}}d\mathbb{P}(\omega),\quad
  \Phi,\, \Psi\in L^2(\Omega;\mathcal{K}).
\end{equation}
We denote by $\|\cdot\|_{L^2(\Omega;\mathcal{K})}$ the norm induced by $\langle\cdot,\cdot\rangle_{L^2(\Omega;\mathcal{K})}$.
As a complex Hilbert space, $L^2(\Omega;\mathcal{K})$ has an ONB of the form $\{Z_{\tau}e_k \mid \tau\in \Gamma,\, k\geq 0\}$.
Here $Z_{\tau}e_k\in L^2(\Omega;\mathcal{K})$ is defined by $[Z_{\tau}e_k](\omega) = Z_{\tau}(\omega)e_k$, $\omega\in \Omega$.
In general, for $\xi\in \mathfrak{h}$ and $u\in \mathcal{K}$, we denote by $\xi u$ the $\mathcal{K}$-valued functional
given by $\omega\mapsto \xi(\omega)u$, which belongs to $L^2(\Omega;\mathcal{K})$ obviously.

\begin{proposition}\label{prop-lift-shift-Bernoulli}
For each $k \geq 0$, there exists a self-adjoint unitary operator $\mathsf{\Xi}_k$ on $L^2(\Omega;\mathcal{K})$ such that
\begin{equation}\label{eq-lift-shift-Bernoulli}
  \mathsf{\Xi}_k(\xi u)= (\Xi_k\xi)u,\quad \xi\in \mathfrak{h},\, u\in \mathcal{K}.
\end{equation}
\end{proposition}

\begin{proof}
Consider the tensor space $\mathfrak{h}\otimes \mathcal{K}$. By the general theory of Hilbert spaces,
there exists a unitary isomorphism $\mathbb{I}\colon L^2(\Omega; \mathcal{K})\rightarrow \mathfrak{h}\otimes \mathcal{K}$ such that
\begin{equation}\label{eq}
  \mathbb{I}(\xi u) = \xi\otimes u,\quad \xi\in \mathfrak{h},\, u\in \mathcal{K}.
\end{equation}
Put $\mathsf{\Xi}_k= \mathbb{I}^{-1}(\Xi_k\otimes I_{\mathcal{K}})\mathbb{I}$ for $k\geq 0$. Then, by Lemma~\ref{lem-annihilation-creation-sum},
we know that each $\mathsf{\Xi}_k$ is a self-adjoint unitary operator $\mathsf{\Xi}_k$ on $L^2(\Omega;\mathcal{K})$ satisfying
(\ref{eq-lift-shift-Bernoulli}).
\end{proof}

Recall that $\{Z_k\mid k\geq 0\}$ is the independent sequence of standard Bernoulli random variables on $(\Omega,\mathscr{F},\mathbb{P})$
that generates $\mathscr{F}$. The next theorem shows that $\mathsf{\Xi}_k$ is actually the multiplication operator determined by $Z_k$
on $L^2(\Omega;\mathcal{K})$.

\begin{theorem}\label{thr-multiplication-property}
For all $k\geq 0$ and all $\Phi\in L^2(\Omega;\mathcal{K})$, it holds true that
\begin{equation}\label{eq-multiplication-property}
  \mathsf{\Xi}_k\Phi =Z_k \Phi,
\end{equation}
where $Z_k \Phi$ signifies the $\mathcal{K}$-functional $\omega\mapsto Z_k(\omega)\Phi(\omega)$ on $(\Omega,\mathscr{F},\mathbb{P})$.
\end{theorem}

\begin{proof}
Let $k\geq 0$ and write $M_k$ for the mapping given by $\Phi\mapsto Z_k\Phi$. Then $M_k$ is a bounded linear operator on $L^2(\Omega;\mathcal{K})$.
On the other hand, using Proposition~\ref{prop-lift-shift-Bernoulli} and Lemma~\ref{lem-annihilation-creation-sum}, we have
\begin{equation*}
  \mathsf{\Xi}_k(\xi u)= M_k(\xi u),\quad \forall\, \xi\in \mathfrak{h},\, \forall\, u\in \mathcal{K}.
\end{equation*}
This, together with the totality of the set $\{\xi u\mid \xi\in \mathfrak{h},\, u\in \mathcal{K}\}$ in
$L^2(\Omega;\mathcal{K})$, implies that $\mathsf{\Xi}_k=M_k$.
\end{proof}

\subsection{Bernoulli transform}\label{subsec-bernoulli-transform}

Recall that $\mathfrak{h}$ has an ONB of the form $\{Z_{\sigma}\mid \sigma\in \Gamma\}$, which is called the canonical ONB for $\mathfrak{h}$.

\begin{lemma}\label{lem-wiener-integral}
Let $F\in l^2(\Gamma; \mathcal{K})$. Then the series $\sum_{\sigma\in \Gamma}Z_{\sigma}f(\sigma)$ converges in $L^2(\Omega;\mathcal{K})$,
and moreover, by writing
\begin{equation}\label{eq-wiener-integral}
\check{F} := \sum_{\sigma\in \Gamma}Z_{\sigma}F(\sigma),
\end{equation}
one has $\big\|\check{F}\big\|_{L^2(\Omega;\mathcal{K})} = \|F\|_{l^2(\Omega;\Gamma)}$.
\end{lemma}

\begin{proof}
Clearly, $\sum_{\sigma}Z_{\sigma}F(\sigma)$ is an orthogonal series in $L^2(\Omega;\mathcal{K})$.
On the other hand, we have
\begin{equation*}
  \sum_{\sigma\in \Gamma}\|Z_{\sigma}f(\sigma)\|_{L^2(\Omega;\mathcal{K})}^2
  = \sum_{\sigma\in \Gamma}\int_{\Omega}\|Z_{\sigma}(\omega)f(\sigma)\|_{\mathcal{K}}^2d\mathbb{P}(\omega)
  = \sum_{\sigma\in \Gamma}\|f(\sigma)\|_{\mathcal{K}}^2
  <\infty.
\end{equation*}
Thus $\sum_{\sigma}Z_{\sigma}f(\sigma)$ converges in $L^2(\Omega;\mathcal{K})$ and its sum functional
$\check{F} = \sum_{\sigma\in \Gamma}Z_{\sigma}F(\sigma)$
satisfies that
\begin{equation*}
  \big\|\check{F}\big\|_{L^2(\Omega;\mathcal{K})}^2
    = \sum_{\sigma\in \Gamma}\|Z_{\sigma}F(\sigma)\|_{L^2(\Omega;\mathcal{K})}^2
    = \sum_{\sigma\in \Gamma}\|F(\sigma)\|_{\mathcal{K}}^2
    = \|F\|^2_{l^2(\Gamma;\mathcal{K})},
\end{equation*}
which implies $\big\|\check{F}\big\|_{L^2(\Omega;\mathcal{K})} = \|F\|_{l^2(\Omega;\Gamma)}$.
\end{proof}

Given a bounded complex-valued random variable $\xi$ on $(\Omega,\mathscr{F},\mathbb{P})$ and a functional $\Phi\in L^2(\Omega;\mathcal{K})$,
the functional $\xi\Phi$ defined by $\omega\mapsto \xi(\omega)\Phi(\omega)$ remains in $L^2(\Omega;\mathcal{K})$,
hence the integral $\int_{\Omega}\xi(\omega)\Phi(\omega)d\mathbb{P}(\omega)$ makes sense.

\begin{lemma}\label{lem-Fourier-transform}
Let $\Phi \in L^2(\Omega;\mathcal{K})$ and define a $\mathcal{K}$-valued function $\hat{\Phi}$ on $\Gamma$ as
\begin{equation}\label{eq-Fourier-transform}
\hat{\Phi}(\sigma)=\int_{\Omega}Z_{\sigma}(\omega)\Phi(\omega)d\mathbb{P}(\omega),\quad \sigma\in \Gamma.
\end{equation}
Then $\hat{\Phi}\in l^2(\Gamma; \mathcal{K})$ and satisfies that
$\big\|\hat{\Phi}\big\|_{l^2(\Gamma; \mathcal{K})} = \|\Phi\|_{L^2(\Gamma; \mathcal{K})}$.
\end{lemma}

\begin{proof}
By straightforward calculations, we have
\begin{equation*}
  \begin{split}
  \sum_{\sigma\in \Gamma}\|\hat{\Phi}(\sigma)\|_{\mathcal{K}}^2
  & = \sum_{\sigma\in \Gamma}\sum_{k=0}^{\infty}|\langle e_k, \hat{\Phi}(\sigma)\rangle_{\mathcal{K}}|^2\\
  & = \sum_{\sigma\in \Gamma}\sum_{k=0}^{\infty}\Big|\int_{\Omega}\langle Z_{\sigma}(\omega)e_k,
      \Phi(\omega)\rangle_{\mathcal{K}}d\mathbb{P}(\omega)\Big|^2\\
  & = \sum_{\sigma\in \Gamma}\sum_{k=0}^{\infty}|\langle Z_{\sigma}e_k,  \Phi\rangle_{L^2(\Omega;\mathcal{K})}|^2\\
  &  = \|\Phi\|_{L^2(\Omega;\mathcal{K})}^2,
  \end{split}
\end{equation*}
which implies that $\hat{\Phi}\in l^2(\Gamma;\mathcal{K})$ and
$\big\|\hat{\Phi}\big\|_{l^2(\Gamma; \mathcal{K})} = \|\Phi\|_{L^2(\Gamma; \mathcal{K})}$.
\end{proof}

\begin{theorem}\label{thr-bernoulli-unitary-isomorphism}
There exists a unitary isomorphism $\mathbb{B}\colon l^2(\Gamma;\mathcal{K})\rightarrow L^2(\Omega;\mathcal{K})$ such that
\begin{equation}\label{eq-bernoulli-unitary-isomorphism}
  \mathbb{B}F= \sum_{\sigma\in \Gamma}Z_{\sigma}F(\sigma)\quad \mbox{and}\quad
  [\mathbb{B}^{-1}\Phi](\sigma)=\int_{\Omega}Z_{\sigma}(\omega) \Phi(\omega)d\mathbb{P}(\omega),\;\; \sigma\in \Gamma,
\end{equation}
where $F\in l^2(\Gamma;\mathcal{K})$ and $\Phi\in L^2(\Omega;\mathcal{K})$.
\end{theorem}

\begin{proof}
Define a mapping $\mathbb{B}\colon l^2(\Gamma;\mathcal{K})\rightarrow L^2(\Omega;\mathcal{K})$ as $\mathbb{B}F= \check{F}$,
$F\in l^2(\Gamma;\mathcal{K})$, where $\check{F}$ is the functional as defined in (\ref{eq-wiener-integral}).
By Lemma~\ref{lem-wiener-integral}, $\mathbb{B}$ is an isometric linear mapping, hence is injective.
To show that $\mathbb{B}$ is a unitary isomorphism, we need only to verify its surjectiveness.

Let $\Phi\in L^2(\Omega;\mathcal{K})$ be given and write $F=\hat{\Phi}$. Then, by Lemma~\ref{lem-Fourier-transform}, we know that
$F\in l^2(\Gamma;\mathcal{K})$. For all $\sigma\in \Gamma$ and $k\geq 0$, straightforward calculations give
\begin{equation*}
  \langle Z_{\sigma}e_k, \mathbb{B}F\rangle_{L^2(\Omega;\mathcal{K})}
  = \sum_{\tau\in \Gamma}\langle Z_{\sigma}e_k, Z_{\tau}F(\tau)\rangle_{L^2(\Omega;\mathcal{K})}
  = \langle e_k,F(\sigma)\rangle_{\mathcal{K}}
  = \langle e_k,\hat{\Phi}(\sigma)\rangle_{\mathcal{K}},
\end{equation*}
which, together with $\langle Z_{\sigma}e_k, \Phi\rangle_{L^2(\Omega;\mathcal{K})}= \langle e_k,\hat{\Phi}(\sigma)\rangle_{\mathcal{K}}$,
implies that
\begin{equation*}
  \langle Z_{\sigma}e_k, \mathbb{B}F\rangle_{L^2(\Omega;\mathcal{K})} = \langle Z_{\sigma}e_k, \Phi\rangle_{L^2(\Omega;\mathcal{K})}.
\end{equation*}
Since $\{ Z_{\sigma}e_k\mid \sigma\in \Gamma,\, k\geq 0\}$ is an ONB for $L^2(\Omega;\mathcal{K})$, we have $\mathbb{B}F= \Phi$.
Thus $\mathbb{B}$ is surjective.

Clearly, $\mathbb{B}$ fits the first equality in (\ref{eq-bernoulli-unitary-isomorphism}).
To complete the proof, we still need to show that $\mathbb{B}$ fits the second equality in (\ref{eq-bernoulli-unitary-isomorphism}).
Let $\Phi\in L^2(\Omega;\mathcal{K})$. Then, for all $\sigma\in \Gamma$ and $k\geq0$, we have
\begin{equation*}
\begin{split}
  \langle \delta_{\sigma}e_k, \mathbb{B}^{-1}\Phi\rangle_{l^2(\Gamma;\mathcal{K})}
 & = \langle \mathbb{B}(\delta_{\sigma}e_k), \Phi\rangle_{L^2(\Omega;\mathcal{K})}\\
 & = \langle Z_{\sigma}e_k, \Phi\rangle_{L^2(\Omega;\mathcal{K})}
   = \langle e_k, \hat{\Phi}(\sigma)\rangle_{\mathcal{K}}
   = \langle \delta_{\sigma}e_k, \hat{\Phi}\rangle_{l^2(\Gamma;\mathcal{K})},
\end{split}
\end{equation*}
which implies that $\mathbb{B}^{-1}\Phi=\hat{\Phi}$. Hence, by Lemma~\ref{lem-Fourier-transform},
$\mathbb{B}$ fits the second equality in (\ref{eq-bernoulli-unitary-isomorphism}).
\end{proof}

\begin{definition}
The unitary isomorphism $\mathbb{B}$ is called Bernoulli transform from $l^2(\Gamma;\mathcal{K})$ to $L^2(\Omega;\mathcal{K})$.
\end{definition}

Recall that $\mathsf{S}_k$, $k\geq 0$ are self-adjoint unitary operators on $l^2(\Gamma;\mathcal{K})$,
which can be thought of as lifts of the shift operators on $(\Gamma,\sim)$. The next proposition,
together with Theorem~\ref{thr-multiplication-property}, shows that these operators are unitarily equivalent to multiplication operators.

\begin{proposition}
For all $k\geq 0$, it holds true that $\mathsf{\Xi}_k = \mathbb{B}\mathsf{S}_k\mathbb{B}^{-1} $,
namely $\mathsf{\Xi}_k$ is unitarily equivalent to $\mathsf{S}_k$ through $\mathbb{B}$.
\begin{equation*}
\begin{CD}
l^2(\Gamma,\mathcal{K})                             @< \mathbb{B}^{-1} <<        L^2(\Omega; \mathcal{K})\\
@V \mathsf{S}_k VV                                   @VV \mathsf{\Xi}_k \,=\, \mathbb{B}\mathsf{S}_k\mathbb{B}^{-1} V \\
l^2(\Gamma,\mathcal{K})                             @>> \mathbb{B} >  L^2(\Omega; \mathcal{K})
\end{CD}
\end{equation*}
\end{proposition}

\begin{proof}
Let $k\geq 0$ and $\Phi\in L^2(\Omega;\mathcal{K})$ be given. Then, by writing $F=\mathbb{B}^{-1}\Phi$, we have
\begin{equation*}
  (\mathbb{B}\mathsf{S}_k\mathbb{B}^{-1})\Phi
  = \sum_{\sigma\in \Gamma}Z_{\sigma}(\mathsf{S}_kF)(\sigma)
  = \sum_{\sigma\in \Gamma}Z_{\sigma}F(\sigma \triangle k)
  = \sum_{\tau\in \Gamma}Z_{\tau \triangle k}F(\tau)
  = Z_k\mathbb{B}F
  = Z_k\Phi,
\end{equation*}
which together with Theorem~\ref{thr-multiplication-property} implies $(\mathbb{B}\mathsf{S}_k\mathbb{B}^{-1})\Phi=\mathsf{\Xi}_k\Phi$.
It then follows from the arbitrariness of $\Phi\in L^2(\Omega;\mathcal{K})$ that $(\mathbb{B}\mathsf{S}_k\mathbb{B}^{-1})=\mathsf{\Xi}_k$.
\end{proof}

Given a bounded operator $T$ on $\mathcal{K}$, there exists a bounded operator $\ddot{T}$ on $L^2(\Omega;\mathcal{K})$
such that $\|\ddot{T}\|=\|T\|$ and
\begin{equation*}
  \ddot{T}\Phi = T\circ\Phi,\quad \Phi\in L^2(\Omega;\mathcal{K}),
\end{equation*}
where $T\circ\Phi$ means the composition of $T$ and $\Phi$. We call $\ddot{T}$ the lift of $T$ to $L^2(\Omega;\mathcal{K})$.

\begin{theorem}\label{thr-evolution-operator-bernoulli-transform}
Let $\mathfrak{C}=\{C_k \mid k\geq 0\}$ an ICOS on $\mathcal{K}$. Then, in the sense of strong convergence, it holds true that
\begin{equation}\label{eq-evolution-operator-bernoulli-transform}
  \mathbb{B}\mathsf{W}_{\mathfrak{C}}\mathbb{B}^{-1} = \sum_{k=0}^{\infty}\mathsf{\Xi}_k\ddot{C}_k,
\end{equation}
where $\mathsf{W}_{\mathfrak{C}}$ is the unitary operator generated by $\mathfrak{C}$ on $l^2(\Gamma;\mathcal{K})$
and $\ddot{C}_k$ is the lift of $C_k$ to $L^2(\Omega;\mathcal{K})$.
\begin{equation*}
\begin{CD}
l^2(\Gamma,\mathcal{K})                             @< \mathbb{B}^{-1} <<        L^2(\Omega; \mathcal{K})\\
@V \mathsf{W}_{\mathfrak{C}} VV                                   @VV \mathbb{B}\mathsf{W}_{\mathfrak{C}}\mathbb{B}^{-1} V \\
l^2(\Gamma,\mathcal{K})                             @>> \mathbb{B} >  L^2(\Omega; \mathcal{K})
\end{CD}
\end{equation*}
\end{theorem}

\begin{proof}
It can be verified that $\mathbb{B}\tilde{C}_k\mathbb{B}^{-1}=\ddot{C}_k$ for all $k\geq 0$. Thus, for all $n\geq 0$, we have
\begin{equation*}
  \sum_{k=0}^{n}\mathsf{\Xi}_k\ddot{C}_k = \mathbb{B}\Big(\sum_{k=0}^{n}\mathsf{S}_k\tilde{C}_k\Big)\mathbb{B}^{-1}.
\end{equation*}
This, together with Theorem~\ref{thr-evolution-operator-decomposition}, implies that operator series
$\sum_{k=0}^{\infty}\mathsf{\Xi}_k\ddot{C}_k$ converges strongly and moreover (\ref{eq-evolution-operator-bernoulli-transform})
holds in the strong convergence.
\end{proof}

\subsection{Probability distribution formula via Bernoulli transform}\label{subsec-PD-formula-mainfinding}

In this subsection, we assume that $U$ is a unitary operator on $\mathcal{K}$ and $\mathfrak{C}=\{C_k\mid k\geq 0\}$ is the standard ICOS
generated by $U$, namely $C_k= |e_k\rangle\!\langle e_k|U$, $k\geq 0$, where $\{e_k\mid k\geq 0\}$ is the ONB for $\mathcal{K}$.
As in the previous section, $\mathsf{W}_{\mathfrak{C}}$ is the unitary operator generated by $\mathfrak{C}$ on $l^2(\Gamma;\mathcal{K})$.

Let us consider probability distributions of the walk $\mathsf{W}_{\mathfrak{C}}$ via Bernoulli transform $\mathbb{B}$.
For brevity, we write \begin{equation}\label{eq-bernoulli-evolution-operator}
\mathsf{U}_{\mathfrak{C}}:= \mathbb{B}\mathsf{W}_{\mathfrak{C}}\mathbb{B}^{-1}.
\end{equation}
As is easily seen, $\mathsf{U}_{\mathfrak{C}}$ is a unitary operator on $L^2(\Omega;\mathcal{K})$.

Recall that $\{Z_k\mid k\geq 0\}$ is the independent sequence of standard Bernoulli random variables on probability space
$(\Omega,\mathscr{F},\mathbb{P})$ that generates $\mathscr{F}$. We introduce a family of self-adjoint unitary operators on $\mathcal{K}$
as follows:
\begin{equation}\label{eq-D-operator}
  D(\omega):= \sum_{k=0}^{\infty}Z_k(\omega)|e_k\rangle\!\langle e_k|,\quad \omega\in \Omega.
\end{equation}

\begin{proposition}
For each $\Phi\in L^2(\Omega;\mathcal{K})$, the $\mathcal{K}$-functional $\omega\mapsto D(\omega)U\Phi(\omega)$
belongs to $L^2(\Omega;\mathcal{K})$ and moreover it holds that
\begin{equation}\label{eq-termwise-integral}
  \int_{\Omega} D(\omega)U\Phi(\omega) d\mathbb{P}(\omega)
  = \sum_{k=0}^{\infty}\int_{\Omega}Z_k(\omega)C_k\Phi(\omega)d\mathbb{P}(\omega).
\end{equation}
\end{proposition}

\begin{proof}
Let $\Phi\in L^2(\Omega;\mathcal{K})$ be given. It is not hard to verify that the $\mathcal{K}$-functional belongs
to $L^2(\Omega;\mathcal{K})$. On the other hand, for all $n\geq 0$ we have
\begin{equation*}
  \Big\|\sum_{k=0}^n Z_k(\omega)C_k\Phi(\omega)\Big\|_{\mathcal{K}}
  = \Big\|\sum_{k=0}^n Z_k(\omega)|e_k\rangle\!\langle e_k|U\Phi(\omega)\Big\|_{\mathcal{K}}
  \leq \|\Phi(\omega)\|_{\mathcal{K}},\quad \mbox{$\mathbb{P}$-a.e. in $\Omega$.}
\end{equation*}
Thus, by the well-known  dominated convergence theorem, (\ref{eq-termwise-integral}) holds.
\end{proof}

\begin{theorem}\label{thr-bernoulli-evolution-represent}
For $\Phi\in L^2(\Omega;\mathcal{K})$, $\mathsf{U}_{\mathfrak{C}}\Phi$ has a representation of the form
\begin{equation}\label{eq--bernoulli-evolution-represent}
  [\mathsf{U}_{\mathfrak{C}}\Phi](\omega)= D(\omega)U\Phi(\omega), \quad \mbox{$\mathbb{P}$-a.e. in $\Omega$.}
\end{equation}
\end{theorem}

\begin{proof}
Let $\Phi\in L^2(\Omega;\mathcal{K})$ be given. By Theorem~\ref{thr-evolution-operator-bernoulli-transform}, we know that
\begin{equation*}
  \mathsf{U}_{\mathfrak{C}}\Phi = \lim_{n\to \infty} \sum_{k=0}^n \mathsf{\Xi}_k\ddot{C}_k\Phi
\end{equation*}
in norm $\|\cdot\|_{L^2(\Omega;\mathcal{K})}$. Thus, there exists a strictly increasing sequence $(n_j)_{j\geq 1}$ of positive integers
such that
\begin{equation*}
  [\mathsf{U}_{\mathfrak{C}}\Phi](\omega)
  =\lim_{j\to \infty}\Big[\sum_{k=0}^{n_j} \mathsf{\Xi}_k\ddot{C}_k\Phi\Big](\omega),\quad \mbox{$\mathbb{P}$-a.e. in $\Omega$.}
\end{equation*}
On the other hand, for all $j\geq 1$, straightforward calculations yield
\begin{equation*}
  \Big[\sum_{k=0}^{n_j} \mathsf{\Xi}_k\ddot{C}_k\Phi\Big](\omega)
  = \Big[\sum_{k=0}^{n_j}Z_k(\omega)|e_k\rangle\!\langle e_k|\Big]U\Phi(\omega),\quad \mbox{$\mathbb{P}$-a.e. in $\Omega$.}
\end{equation*}
Letting $j\rightarrow \infty$ and using (\ref{eq-D-operator}), we finally get
\begin{equation*}
  [\mathsf{U}_{\mathfrak{C}}\Phi](\omega) = D(\omega)U\Phi(\omega),\quad \mbox{$\mathbb{P}$-a.e. in $\Omega$.}
\end{equation*}
This complete the proof.
\end{proof}

The next theorem provides a Bernoulli transform-based formula for calculating probability distributions of the walk $\mathsf{W}_{\mathfrak{C}}$
for a general initial state.

\begin{theorem}\label{thr-prob-distribution-formula-2}
Consider the walk $\mathsf{W}_{\mathfrak{C}}$. Let $F_0\in l^2(\Gamma;\mathcal{K})$ be the initial state.
Then, for all $n\geq 0$ and $\sigma\in \Gamma$, it holds that
\begin{equation}\label{eq-walk-probability-bernoulli-transform}
  P_n(\sigma\!\mid\! F_0)
  = \Big\|\int_{\Omega}Z_{\sigma}(\omega)[D(\omega)U]^n\Phi_0(\omega)d\mathbb{P}(\omega)\Big\|_{\mathcal{K}}^2,
\end{equation}
where $\Phi_0=\mathbb{B}F_0$, namely the Bernoulli transform of $F_0$.
\end{theorem}

\begin{proof}
Let $n\geq 0$ and $\sigma\in \Gamma$ be given. Write $F_n=\mathsf{W}_{\mathfrak{C}}^nF_0$ and $\Phi_n=\mathbb{B}F_n$.
Then using Theorem~\ref{thr-bernoulli-unitary-isomorphism} we get
\begin{equation*}
  F_n(\sigma) = [\mathbb{B}^{-1}\Phi_n](\sigma)= \int_{\Omega}Z_{\sigma}(\omega)\Phi_n(\omega)d\mathbb{P}(\omega).
\end{equation*}
On the other hand, using (\ref{eq-bernoulli-evolution-operator}) we find $\Phi_n= \mathsf{U}_{\mathfrak{C}}^n\Phi_0$,
which together with Theorem~\ref{thr-bernoulli-evolution-represent} gives
\begin{equation*}
  \Phi_n(\omega)= [D(\omega)U]^n\Phi_0(\omega),\quad \mbox{$\mathbb{P}$-a.e in $\Omega$}.
\end{equation*}
Thus, we further have
\begin{equation*}
  F_n(\sigma) = \int_{\Omega}Z_{\sigma}(\omega)[D(\omega)U]^n\Phi_0(\omega)d\mathbb{P}(\omega),
\end{equation*}
which together with (\ref{eq-walk-probability}) yields (\ref{eq-walk-probability-bernoulli-transform}).
\end{proof}

Recall that $\Gamma$ is the finite power set of $\mathbb{N}$. Thus $\Gamma$ contains the empty set $\emptyset$.
In other words, $\emptyset$ is a special vertex of $(\Gamma,\sim)$, which can be viewed as the ``origin'' of $(\Gamma,\sim)$.
In the following, we set $2\mathbb{N}:=\{2k\mid k\in \mathbb{N}\}$ and $2\mathbb{N}+1:=\{2k+1\mid k\in \mathbb{N}\}$.
We also set
\begin{equation*}
\Gamma^{(1)}:=\{\sigma\mid \sigma\in \Gamma,\, \#(\sigma)=1\}.
\end{equation*}
Note that there exists a bijection $\mathfrak{j}\colon \mathbb{N}\rightarrow \Gamma^{(1)}$ such that $\mathfrak{j}(k) =\{k\}$, $k\in \mathbb{N}$,
where $\{k\}\in \Gamma^{(1)}$. We call $\mathfrak{j}$ the natural bijection from $\mathbb{N}$ to $\Gamma^{(1)}$.

From Theorem~\ref{thr-prob-distribution-formula-2}, we can immediately come to the next result, which shows that
the walk $\mathsf{W}_{\mathfrak{C}}$ exhibits oscillatory localization under some mild conditions.

\begin{theorem}\label{thr-app-result-1}
Suppose that $D(\omega)U=UD(\omega)$, $\mathbb{P}$-a.e. in $\Omega$ and the initial state is such that $F_0=\delta_{\emptyset}u_0$,
 where $u_0\in \mathcal{K}$ with $\|u_0\|_{\mathcal{K}}=1$. Then, at time $n\in 2\mathbb{N}$ the walk $\mathsf{W}_{\mathfrak{C}}$ has a probability distribution of the form
\begin{equation}\label{eq-prob-distrib-even}
  P_n(\sigma \!\mid\! F_0)=
  \left\{
    \begin{array}{ll}
      1, & \hbox{$\sigma=\emptyset$;} \\
      0, & \hbox{$\sigma\in \Gamma$ with $\sigma \ne \emptyset$,}
    \end{array}
  \right.
\end{equation}
whereas at time $n\in 2\mathbb{N}+1$ the walk $\mathsf{W}_{\mathfrak{C}}$ has a probability distribution of the following form
  \begin{equation}\label{eq-prob-distrib-odd}
    P_n(\sigma \!\mid\! F_0)=
    \left\{
      \begin{array}{ll}
        |\langle e_{\mathfrak{j}^{-1}(\sigma)}, U^nu_0\rangle_{\mathcal{K}}|^2, & \hbox{$\sigma\in \Gamma^{(1)}$;} \\
        0, & \hbox{$\sigma\in \Gamma \setminus \Gamma^{(1)}$,}
      \end{array}
    \right.
  \end{equation}
where $\mathfrak{j}^{-1}$ signifies the inverse of $\mathfrak{j}$.
\end{theorem}

\begin{proof}
By a lengthy and straightforward calculation, we have
\begin{equation*}
 [D(\omega)U]^n\Phi_0(\omega)=\Big[\sum_{k=0}^{\infty}[Z_k(\omega)]^n|e_k\rangle\!\langle e_k|\Big]U^n\Phi_0(\omega),\quad
\mbox{$\mathbb{P}$-a.e. in $\Omega$}.
\end{equation*}
Note that $\Phi_0(\omega)=[\mathbb{B}F_0](\omega)= u_0$, $\forall\, \omega\in \Omega$. Thus, by Theorem~\ref{thr-prob-distribution-formula-2},
we get
\begin{equation*}
\begin{split}
P_n(\sigma\!\mid\! F_0)
  &= \Big\|\int_{\Omega}Z_{\sigma}(\omega)[D(\omega)U]^n\Phi_0(\omega)d\mathbb{P}(\omega)\Big\|_{\mathcal{K}}^2\\
  &= \Big\|\sum_{k=0}^{\infty}\int_{\Omega}Z_{\sigma}(\omega)[Z_k(\omega)]^n
      \langle e_k,U^nu_0\rangle_{\mathcal{K}}e_kd\mathbb{P}(\omega)\Big\|_{\mathcal{K}}^2\\
  &= \Big\| \sum_{k=0}^{\infty}\langle Z_{\sigma}, Z_k^n\rangle_{\mathfrak{h}}
            \langle e_k,U^nu_0\rangle_{\mathcal{K}}e_k \Big\|_{\mathcal{K}}^2\\
  &= \sum_{k=0}^{\infty}|\langle Z_{\sigma}, Z_k^n\rangle_{\mathfrak{h}}|^2 |\langle e_k,U^nu_0\rangle_{\mathcal{K}}|^2.
\end{split}
\end{equation*}
In case of $n\in 2\mathbb{N}$, we find $Z_k^n=1$, which together with the above formula gives (\ref{eq-prob-distrib-even}).
In case of $n\in 2\mathbb{N}+1$, we have $Z_k^n=Z_k$, which together with the above formula yields (\ref{eq-prob-distrib-odd}).
\end{proof}

A sequence $(p_k)_{k\geq 0}$ of real numbers is called a probability distribution on $\mathbb{N}$ if if satisfies that
$p_k\geq 0$ for all $k\geq 0$ and $\sum_{k=0}^{\infty}p_k =1$. The next result shows that via the walk $\mathsf{W}_{\mathfrak{C}}$
one can realize an arbitrary probability distribution on $\mathbb{N}$.

\begin{theorem}\label{thr-produce-prob-dist}
Suppose that $U=\sum_{k=0}^{\infty}\mathrm{e}^{\mathrm{i}\theta_k}|e_k\rangle\!\langle e_k|$ with $(\theta_k)_{k\geq 0}$
being a sequence in $[0,2\pi]$. Let the initial state be such that $F_0=\delta_{\emptyset}u_0$ with
\begin{equation}\label{eq-initial-state-special-1}
  u_0= \sum_{k=0}^{\infty}\sqrt{p_k}\, e_k,
\end{equation}
where $(p_k)_{k\geq 0}$ is a probability distribution on $\mathbb{N}$. Then at time
$n\in 2\mathbb{N}+1$ the walk $\mathsf{W}_{\mathfrak{C}}$ has a probability distribution of the form
  \begin{equation}\label{eq-3-23}
    P_n(\sigma \!\mid\! F_0)=
    \left\{
      \begin{array}{ll}
        p_k, & \hbox{$\sigma =\{k\}$, $k\geq 0$;} \\
        0, & \hbox{$\sigma\in \Gamma \setminus \Gamma^{(1)}$,}
      \end{array}
    \right.
  \end{equation}
where $\{k\}$ is the vertex of $(\Gamma,\sim)$ consisting only of $k$.
\end{theorem}

\begin{proof}
According to the spectral theory of operators, we can see that $D(\omega)U=UD(\omega)$, $\mathbb{P}$-a.e. in $\Omega$.
Thus, the conditions required in Theorem~\ref{thr-app-result-1} are all satisfied.
Let $n\in 2\mathbb{N}+1$ and $\sigma =\{k\}$, where $k\geq 0$. Then, in viewing of (\ref{eq-initial-state-special-1}), we have
\begin{equation*}
  U^nu_0 = \sum_{k=0}^{\infty}\mathrm{e}^{\mathrm{i}n\theta_k}\sqrt{p_k}\,e_k,
\end{equation*}
which together with Theorem~\ref{thr-app-result-1} yields $P_n(\{k\} \!\mid\! F_0)=p_k$.
For $\sigma\in \Gamma \setminus \Gamma^{(1)}$, using Theorem~\ref{thr-app-result-1} we immediately have
$P_n(\sigma \!\mid\! F_0)=0$.
\end{proof}

\begin{remark}\label{rem-poisson-distrib}
Let $U$ be the same as in Theorem~\ref{thr-produce-prob-dist} and $F_0=\delta_{\emptyset}u_0$ with
\begin{equation}\label{eq-3-24}
  u_0= \sum_{k=0}^{\infty}\sqrt{\frac{\mathrm{e}^{-\lambda}\lambda^k}{k!}}\, e_k,
\end{equation}
where $\lambda > 0$ is a constant. Then at time $n\in 2\mathbb{N}+1$ the walk $\mathsf{W}_{\mathfrak{C}}$ produces the Poisson distribution:
\begin{equation}\label{eq-3-25}
   P_n(\{k\} \!\mid\! F_0)= \frac{\mathrm{e}^{-\lambda}\lambda^k}{k!},\quad k\geq 0,
\end{equation}
where $\{k\}\in \Gamma$ is the single-element set consisting of $k$.
\end{remark}

\section{Conclusion remarks}

As a novel example of LIGs, the IDH admits a group structure and has found application in the study
of Anderson localization. As is seen, in this paper we introduced and investigated a model of DTQW on the IDH.

One of our main results is Theorem~\ref{thr-produce-prob-dist} together with Remark~\ref{rem-poisson-distrib},
which shows that the model can produce any probability distribution on the nonnegative integer set, especially the Poisson distribution.
This gives one more application example of quantum walks in the classical probability theory.

Localization was first observed in DTQWs by Mackay et al. \cite{mackay}. Later such behavior was analytically proved to persist for all time
by Inui, Konishi and Konno \cite{inui}. In 2016, Ambainis et al. \cite{ambainis} introduced another type of localization,
termed as oscillatory localization, where the quantum walker of a DTQW jumps back and forth between two locations.
Among others, they showed that oscillatory localization may occur on a variety of LFGs. Here in this paper, our Theorem~\ref{thr-app-result-1}
shows that oscillatory localization may also occur on LIGs, especially on the IDH.

\section*{Acknowledgements}

This work was supported by the Shanghai Institute for Mathematics and Interdisciplinary Sciences (SIMIS)
under the Startup Research Fund (Grant No. 2302-SRFP-2026-0034).

\end{document}